\documentclass[aps,prc,longbibliography,reprint,twocolumn,floatfix,nofootinbib]{revtex4-2}

\usepackage[T1]{fontenc}
\usepackage{lmodern}
\usepackage{amsmath,amssymb,graphicx,booktabs,xcolor}
\usepackage[colorlinks=true,linkcolor=black,citecolor=teal,urlcolor=teal,
pdfauthor={Roli Esha},pdftitle={Flavor composition and the two-point energy-correlator peak in proton-proton collisions from 200 GeV to 13 TeV}]{hyperref}

\newcommand{\pt}{p_{\mathrm T}}
\newcommand{\phat}{\hat p_{\mathrm T}}
\newcommand{\gev}{\,\mathrm{GeV}}
\newcommand{\fig}[3]{\begin{figure*}[tp]\centering\includegraphics[width=.94\textwidth]{#1}\caption{#2}\label{#3}\end{figure*}}
\begin{document}

\title{Flavor composition and the two-point energy-correlator peak in proton--proton collisions from 200 GeV to 13 TeV}
\author{Roli Esha}
\email{roli.esha@stonybrook.edu}
\affiliation{Department of Physics and Astronomy, Stony Brook University, Stony Brook, NY 11794-3800, USA}

\date{\today}

\begin{abstract}
The effect of jet flavor composition on the peak of the
two-point energy correlator is studied in \textsc{Pythia}~8
simulations of proton--proton collisions at 200~GeV and 13~TeV.
After underlying-event subtraction, the jet transverse momentum
spectra are matched and the quark fractions are exchanged between
the two energies. For 15--20~GeV jets, the change in quark fraction
accounts for 61\% of the inclusive peak shift under ancestry
labeling and 46\% under nearest-parton matching, averaged over all
exchange orders. The difference in attribution for the same
inclusive shift persists with a common tune and decreases when
unlabeled jets are grouped with gluons. In a
separate dijet study, quark fractions inferred from charged-particle
multiplicity depend on the track momentum threshold. The angular
tests do not reject the extracted distributions even when the
inferred fractions fall below the ancestry lower bounds.
These results illustrate the need for independent constraints on
flavor composition when interpreting peak shifts in heavy-ion
collisions.
\end{abstract}

\maketitle

\section{Introduction}

A high-energy quark or gluon produces a narrow spray of hadrons called a jet.
One way to study how energy is distributed inside a jet is to measure the
angle between each pair of particles. In the two-point energy correlator
(EEC), each pair is weighted by the product of the particle energies or of their
transverse momenta. Energy-weighted
angular correlations were first studied in electron--positron
annihilation~\cite{basham}. Inside a jet, the correlation density reaches a
maximum at a characteristic angle~\cite{komiske}.

The peak separates two angular regimes. At small separations, nearly uncorrelated
hadrons give a rising pair weight per unit angle. A ring of fixed width
covers more area as its radius grows. At larger separations, collinear
parton splittings give a falling distribution. The peak marks the
turnover between these hadron- and parton-dominated regimes~\cite{komiske,alice}.
For a measurement based on charged particles,
the peak also depends on how energy is shared among charged hadrons during
hadronization~\cite{lee,jaarsma}. STAR, ALICE, CMS, and LHCb have measured the EEC
over a wide range of jet momenta and
rapidities~\cite{star,alice,cms,lhcb}. The peak position can be expressed as an
angle, $R_{\rm peak}$, or as a momentum scale,
$x_{\rm peak}=R_{\rm peak}\langle\pt\rangle$. Here $\pt$ denotes
transverse momentum and the brackets denote the average over selected
jets. The momentum definition varies by experiment. Even at the same
angle, the scale changes if a charged-jet momentum is used in place of
a full-jet momentum. Differences between the reported scales can
therefore arise from the jet selection and the peak fit as well as
from the underlying particle distributions.

An inclusive jet sample contains both quark and gluon jets. Their angular
distributions can differ~\cite{gras,insidejets}. Changing their relative
abundance can therefore move the inclusive peak even if the distribution for each flavor stays
fixed. This effect matters for the interpretation of heavy-ion data. CMS
measured a change in the charged-particle correlator between proton--proton
and lead--lead collisions at 5.02~TeV~\cite{cmsaa}. Interactions with the medium can modify radiation inside a
jet~\cite{andresprl,andres,yangprl}. Energy loss can also change
the relative abundance of quark and gluon jets at a given transverse
momentum~\cite{spousta,apolinario}. Both effects can contribute to
the measured peak shift. Even in vacuum, hadronization can change
the reconstructed jet momentum and therefore affect which jets
satisfy the selection criteria~\cite{rhicangularities}.

In proton--proton collisions, the flavor mixture changes with collision
energy~\cite{baron}. This provides a way to study the composition effect
in vacuum. Figure~\ref{fig:gap} compares \textsc{Pythia}~8.318 simulations
at two energies~\cite{pythia}. The Detroit tune is used at 200~GeV for the Relativistic
Heavy Ion Collider (RHIC), and the Monash 2013 tune is used at 13~TeV for
the Large Hadron Collider (LHC)~\cite{detroit,monash}. The activity accompanying the
hard scattering is called the underlying event. After subtraction of
this contribution, the full-jet transverse momentum spectra are matched.
The quark fractions are then exchanged between the two samples.
Two flavor labels are tested on the same jets. The ancestry rule follows the
descendants of the outgoing hard partons. The nearest-parton rule uses
the angular distance between the jet and an outgoing hard parton. Jets
that receive no label under a given rule are retained as a third category.

\fig{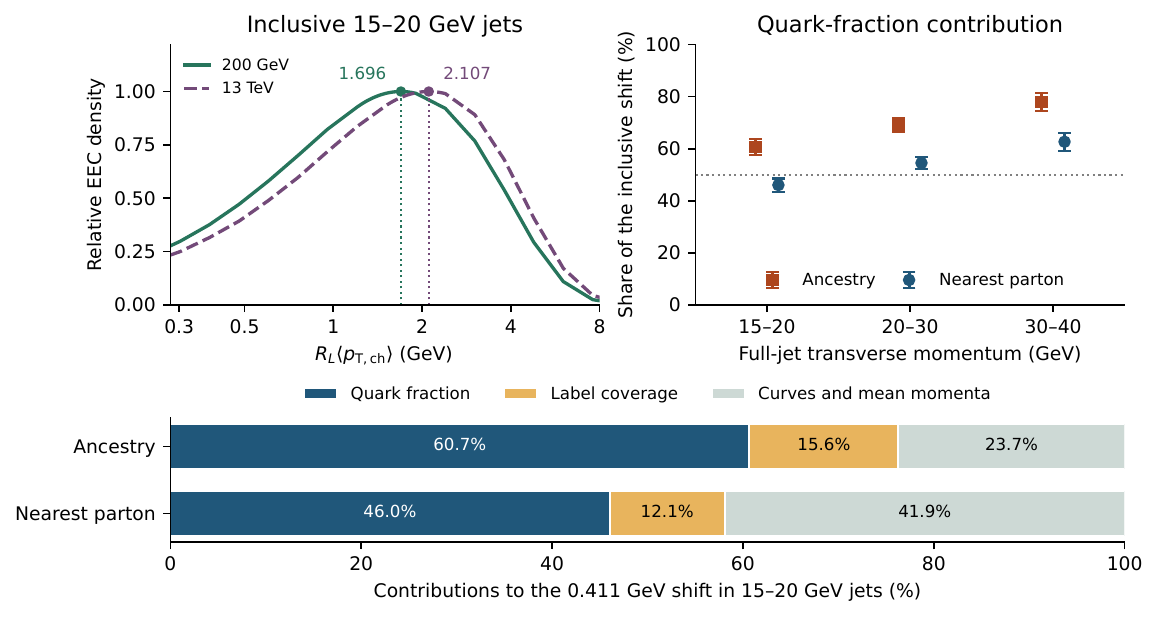}{Inclusive peak shift in matched \textsc{Pythia}~8.318
simulations after underlying-event subtraction. At upper left, the
smoothed charged-pair EECs for 15--20~GeV jets at 200~GeV (Detroit)
and 13~TeV (Monash) are divided by their fitted maxima for display.
The dots mark the fitted peaks on the mean charged momentum scale.
At upper right, the share attributed to the change in quark fraction
is shown for each jet momentum range. Error bars give one bootstrap standard
deviation, and the dotted line marks half of the shift. The lower panel divides the 15--20~GeV shift among the
three inputs exchanged in Sec.~\ref{sec:exchange}. The percentages
give the contributions averaged over all exchange orders in the matched simulation.}{fig:gap}

For matched 15--20~GeV jets, the inclusive peak rises by $0.411\gev$
from RHIC to the LHC. The order-averaged share attributed to the change
in quark fraction is 60.7\% under ancestry labeling and 46.0\%
under nearest-parton matching. Much of this difference depends on
how jets without a flavor label enter the comparison.

The flavor of the initiating parton cannot be observed directly.
Charged-particle multiplicity provides an alternative means of
estimating the quark and gluon fractions needed to interpret
the peak shift. In simulated dijets with CMS-like cuts, the jet topics
method~\cite{topics,operational} is used to infer quark fractions
from two regions of pseudorapidity. The fractions and the angular
curves extracted with them are tested separately against the
generator labels.

Sections~\ref{sec:definitions} and~\ref{sec:flavourpeaks} define the
observable and the underlying-event subtraction.
Section~\ref{sec:exchange} quantifies the composition contribution.
Sections~\ref{sec:data} and~\ref{sec:model} compare the peaks with
data and examine generator dependence. Section~\ref{sec:demix}
tests the multiplicity method. Section~\ref{sec:conclusions}
summarizes the results.

\begin{table*}[t]
\caption{Pair definitions and peak scales for the common reference and
the four experimental selections. The transverse momentum cut applies
to each particle in a pair. The pair weight is $u_i u_j/Q_J^2$ in
Eq.~\eqref{eq:eec}. The mean of the last column multiplies $R_{\rm peak}$.
For STAR the EEC is also normalized to unit area.}\label{tab:weights}
\centering\small
\setlength{\tabcolsep}{4pt}
\begin{tabular}{@{}lllccll@{}}\toprule
Selection & Jets & Pairs & $\pt^i$ (GeV) & $u_i$ & $Q_J$ & Momentum for $x_{\rm peak}$\\\midrule
Reference & full, $R=0.4$ & charged, unordered & $>0.2$ & $\pt^i$ & $\sum_{\rm ch}\pt$ & $\sum_{\rm ch}\pt$\\
STAR & full, $R=0.4,0.6$ & charged, ordered & $0.2$--$30$ & $E_i$ & full-jet $\pt$ & full-jet $\pt$\\
ALICE & charged, $R=0.4$ & charged, ordered & $>1$ & $\pt^i$ & charged-jet $\pt$ & charged-jet $\pt$\\
CMS & full, $R=0.4$ & all, ordered & $>1$ & $E_i$ & full-jet $E$ & full-jet $\pt$\\
LHCb & full, $R=0.5$ & charged hadrons, unordered & $>0.25$ & $\pt^i$ & full-jet $\pt$ & full-jet $\pt$\\\bottomrule
\end{tabular}\end{table*}

\section{Event samples and observable}
\label{sec:definitions}

\subsection{Simulated event samples}

The nominal proton--proton samples are generated with
\textsc{Pythia}~8.318~\cite{pythia}. The Detroit tune is used at
$200\gev$~\cite{detroit}, and the Monash 2013 tune is used at 5.02, 7,
and 13~TeV~\cite{monash}. Each tune specifies a set of generator
parameters constrained by collider data. Additional samples are generated
with Monash at $200\gev$ and with CP5 at the LHC~\cite{cp5}. Separate samples test the
effects of multiparton interactions (MPI), color reconnection, and
the decays of long-lived strange hadrons. The color-reconnection
variants CR1 and CR2 apply the QCD-based model with the recommended
\textsc{Pythia} settings and the gluon-move model with default
parameters, respectively. The comparison with
\textsc{Herwig}~7.3.0 and its default tune and CT14 LO parton
distributions tests a different shower, cluster hadronization, and
underlying-event model~\cite{herwig}.

Dijet events are generated over successive intervals of the
hard-scattering transverse momentum $\phat$. For each interval
$s$, the initial event weight is $\sigma_s/N_s$, where $\sigma_s$
is the corresponding cross section and $N_s$ is the number of
generated events. At low $\phat$, multiple parton scatterings can
occur in a single event. To count each event only once, the nominal
\textsc{Pythia} samples at 200~GeV, 5.02~TeV, and 7~TeV are
reweighted to reproduce the spectrum of the hardest scattering
in nondiffractive events. At 13~TeV, nondiffractive events are
used directly below $\phat=40\gev$ and hard-scattering samples
above this scale. The generator settings, sample sizes, and
weighting procedure are described in Appendix~\ref{app:slices}.

\subsection{Jet selection and energy correlator}

Full jets contain charged and neutral particles. For the common
simulation reference, visible particles with $\pt>0.2\gev$ and
$|\eta|<1.5$ are clustered with the anti-$k_T$ algorithm in
FastJet~\cite{antikt,fastjet}. Here $\eta$ is pseudorapidity.
Jets of radius $R=0.4$ must have $|\eta_{\rm jet}|<0.7$ and at least
two visible constituents. Long-lived strange hadrons decay in this
sample.

The angular separation of particles $i$ and $j$ is
$R_L=R_{ij}=\sqrt{(\eta_i-\eta_j)^2+(\Delta\phi_{ij})^2}$, where
$\Delta\phi_{ij}$ is the difference in azimuth wrapped to $[-\pi,\pi]$.
For the forward LHCb selection, rapidity $y$ replaces
pseudorapidity~\cite{lhcb}. In an angular interval $b$ of width $\Delta R_b$,
the EEC density $H_b$ is
\begin{equation}
 H_b =
 \frac{c_{\rm pair}}{\Delta R_b\sum_J w_J}
 \sum_J w_J
 \sum_{\substack{i,j\in J\\i<j}}
 \frac{u_i u_j}{Q_J^2}\,
 \mathbf{1}\bigl(R_{ij}\in b\bigr).
 \label{eq:eec}
\end{equation}
The outer sum averages over jets $J$ with event weights $w_J$.
The indicator $\mathbf{1}$ selects pairs in the interval $b$. The condition
$i<j$ counts each distinct pair once. The factor $c_{\rm pair}$ is 1 for unordered pairs
and 2 for ordered pairs (Table~\ref{tab:weights}). The particle weight $u_i$
is the energy $E_i$ or transverse momentum $\pt^i$ of particle $i$.
The scale $Q_J$ normalizes the pair weight.

Table~\ref{tab:weights} distinguishes this normalization from the
momentum used to scale the peak angle. For example, CMS pairs are
normalized by the squared jet energy $E^2$, but the angle is multiplied
by the mean full-jet transverse momentum. In the reference sample,
full-jet momentum sets the selection. The scalar sum of charged
transverse momenta, $\pt^{\rm ch}=\sum_{\rm ch}\pt$, sets both $Q_J$
and the peak scale. The sharing of momentum among charged hadrons
therefore affects both parts of the measurement~\cite{track,jaarsma}.

The same issue arises in comparisons of jet angularities calculated
with partons and measured with charged tracks~\cite{zangularities,transferangularities}.

\subsection{Peak determination}
\label{sec:peaks}

The EEC increases approximately linearly with $R_L$ at small
angles and decreases at larger angles. The broad maximum
between these two regions defines the characteristic angular
scale $R_{\rm peak}$. The corresponding momentum scale is
\begin{equation}
  x_{\rm peak}=\langle\pt\rangle R_{\rm peak},
\end{equation}
where $\langle\pt\rangle$ is the mean transverse momentum
specified in Table~\ref{tab:weights}. The mean scalar sum of
charged transverse momenta is used for the common simulation
reference. The mean full-jet transverse momentum is used for
STAR, CMS, and LHCb, whereas the mean charged-jet transverse
momentum is used for ALICE.

Let $F(R_L)$ denote the average EEC density per unit $R_L$.
The peak is determined from this density in all four
experimental comparisons. A fit in $\ln R_L$ changes only
the coordinate used in the fit. A density per unit $\ln R_L$
would introduce an additional factor of $R_L$ and could
shift the maximum.

For the common simulation reference, the range
$0.001\leq R_L\leq1$ is divided into 60 equal intervals
in $\ln R_L$. Adjacent intervals are
merged in pairs. The sum of the pair weights is divided
by the combined width in $R_L$ and assigned to the
geometric center of each interval. A running mean over
three consecutive points is applied to suppress statistical
fluctuations near the maximum.

The highest smoothed point in
$0.2\gev<x<30\gev$, where $x=\langle\pt\rangle R_L$,
and its two neighbors are fitted with a parabola in
$\ln[x/(1\gev)]$. The vertex determines $x_{\rm peak}$.
If the fitted parabola has no maximum, the position of
the highest smoothed point is used. This procedure requires
no assumption about the shape of the EEC away from the
maximum.

For STAR, the angular density is normalized to unit area.
The transition region is fitted with the
function~\cite{star}
\begin{equation}
  F(R_L)=C\,\frac{R_L}{(R_L^2+T)^{3/2}},
  \qquad R_{\rm peak}=\sqrt{\frac{T}{2}}.
  \label{eq:starfit}
\end{equation}
Here $C$ sets the normalization and $T$ determines the
peak position. The function rises linearly at small $R_L$
and decreases as $1/R_L^2$ at large $R_L$. The transition
between these limits produces a smooth maximum.

The published STAR fit parameter is
$P=\langle\pt^{\rm jet}\rangle^2T$. The corresponding
peak scale is therefore
\begin{equation}
  x_{\rm peak}=\sqrt{\frac{P}{2}}.
\end{equation}

A separate comparison is made by applying the same fit
procedure to the published STAR spectrum and the Detroit
simulation. The function in Eq.~\eqref{eq:starfit} is
averaged over each angular interval with its center in
$1\gev<x<6\gev$. The same angular intervals, fit
weights, and mean jet momentum are used for both spectra.
This comparison tests how the extracted difference between
data and simulation depends on the peak determination.

For ALICE, the peak position is determined in two
ways~\cite{alice}. In the first method, the
region near the maximum is fitted separately for each
jet momentum range with a Gaussian in $\ln R_L$,
\begin{equation}
  F(R_L)=C\exp\!\left[
  -\frac{(\ln R_L-\mu)^2}{2\sigma^2}\right],
  \qquad R_{\rm peak}=e^\mu.
  \label{eq:alicefit}
\end{equation}
Here $C$ is the peak height, and $\mu$ and $\sigma$ are
the center and width in $\ln R_L$. The fit is restricted
to $|\ln R_L-\mu|<0.7\sigma$.

In the second method, the three EEC distributions are
combined after scaling the angle by the mean charged-jet
transverse momentum. A global fit is then performed with
the functional form of Eq.~\eqref{eq:starfit}, with $R_L$
replaced by $x$. The published ALICE peak is obtained
by averaging the results of the two methods.

For the present comparison, the local Gaussian fit is
applied to each of the three published angular spectra.
The fit range is updated as $\mu$ and $\sigma$ are
determined. Each fitted angle is multiplied by the
corresponding mean charged-jet transverse momentum.
The individual results and the published combined
ALICE peak are shown in Fig.~\ref{fig:data}.

For CMS, the published inclusive EEC spectra~\cite{cms}
are fitted here with the local Gaussian in
Eq.~\eqref{eq:alicefit}. The fitted angle is multiplied by
the mean full-jet transverse momentum obtained from
the Monash simulation.

At higher jet momenta, the maximum moves toward smaller
angles. Only the 97--220~GeV selection contains enough
angular points near the maximum to constrain the local
fit. A peak is therefore quoted only for this selection.

For LHCb, the published peak positions are used for
forward jets recoiling against a $Z$ boson~\cite{lhcb}.
The experimental fits are performed over symmetric
angular ranges around each maximum. The range is varied
to estimate the associated systematic uncertainty.

In simulation, the peak is determined with the local
Gaussian in Eq.~\eqref{eq:alicefit} and scaled by the
mean full-jet transverse momentum. The STAR function
is also fitted to the same spectra over
$1\gev<x<6\gev$. The difference between the two
estimates measures the sensitivity to the fit function.

These fits differ in how much of the angular distribution
is used to locate the peak. The STAR function describes
the transition from the rising to the falling part of the
EEC. The local Gaussian and the reference parabola describe
only the region near the broad maximum.

To test how the choice of fit affects the matched
15--20~GeV comparison, the reference parabola is replaced
by the STAR function. The jet selection and momentum scale
are kept fixed. The inclusive peak
shift changes from $0.411\gev$ to $0.323\gev$.
The composition share changes from 46.0\% to 42.4\%
for nearest-parton matching and from 60.7\% to 56.2\%
for ancestry labeling
(Appendix~\ref{app:labelled}). The ancestry rule
gives a larger composition contribution for either
choice of peak fit.

\subsection{Jet flavor and sample composition}

In simulation, the event record provides
information about the outgoing hard partons and their
subsequent evolution through the parton shower. However,
the association between a reconstructed jet and an
outgoing hard parton depends on the labeling procedure.
Two such procedures are considered in this study.

In the \textsc{Pythia} and \textsc{Herwig} dijet samples, the two
outgoing partons from the primary hard scattering are identified
before the parton shower. A quark label includes quarks
and antiquarks of all five flavors, including charm and
bottom. Partons produced in secondary scatterings are
excluded from the list of hard partons used for labeling.

The ancestry rule follows the evolution of each outgoing
hard parton through the parton shower. The partons that
enter hadronization are identified from the event record
and traced back through the first listed parent at each step. In
\textsc{Pythia}, these are the partons that enter string
fragmentation. In \textsc{Herwig}, they are the partons
that enter cluster formation.

For each reconstructed jet, all fragmenting partons within
a distance $R$ of the jet axis are considered. The fraction
of their scalar transverse momentum associated with an
outgoing hard parton $a$ is
\begin{equation}
  z_a =
  \frac{\displaystyle\sum_{i\in D_a}\pt^i}
       {\displaystyle\sum_{i\in J_R}\pt^i},
  \label{eq:ancestry}
\end{equation}
where $J_R$ denotes the set of fragmenting partons within
the jet cone and $D_a$ is the subset descended from
parton $a$. The denominator includes contributions from
all sources, including secondary scatterings.

The jet is assigned the flavor of parton $a$ if
$z_a>0.5$. If neither parton satisfies this condition or the cone
contains no fragmenting partons, the jet remains unlabeled.

\fig{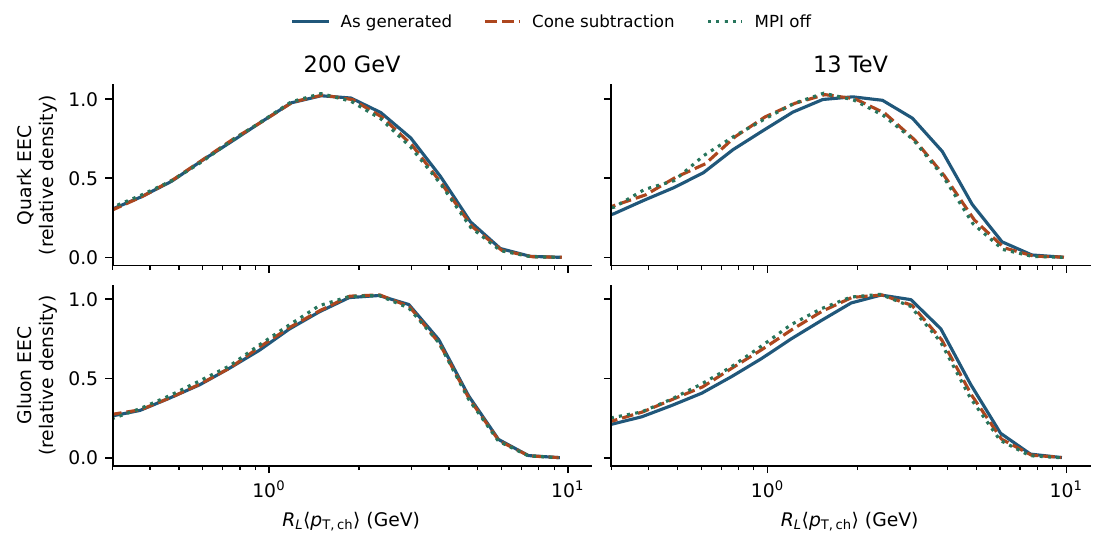}{
Charged-pair EECs in 15--20~GeV full jets at
200~GeV (Detroit, left) and 13~TeV (Monash, right)
before spectrum matching. Quark jets (top) and gluon
jets (bottom) are identified by nearest-parton matching.
Solid curves show the distributions with the underlying
event included. Dashed curves show the distributions
after perpendicular-cone subtraction. Dotted curves
correspond to independent samples generated without
MPI. Each distribution is divided by its own smoothed
maximum to facilitate the comparison of peak positions
and shapes. The peak positions are determined before
this rescaling.}{fig:curves}

For nearest-parton matching, the angular separation between
the reconstructed jet axis and each outgoing hard parton
before the shower is calculated as
\begin{equation}
  \Delta R_{Ja} =
  \sqrt{(\eta_J-\eta_a)^2+(\Delta\phi_{Ja})^2}.
  \label{eq:partonmatch}
\end{equation}
Here $J$ denotes the reconstructed jet and $a$ an outgoing
hard parton. The flavor of the nearest parton is assigned if $\Delta R_{Ja}<R$. If neither hard parton lies
within the jet radius, the jet remains unlabeled.

The distinction between the two procedures becomes
important when radiation and recoil change the direction
of the reconstructed jet relative to the original hard
parton~\cite{gras}. For example, a jet can lie outside
the matching radius of an outgoing gluon while most of
its momentum is still carried by descendants of that
gluon. Such a jet receives a gluon label under ancestry
but remains unlabeled under nearest-parton matching if
neither hard parton lies within the jet radius.

For either labeling rule, the selected jets are divided
into quark, gluon, and unlabeled categories. Let $N_q$,
$N_g$, and $N_U$ denote the corresponding weighted jet
yields. The quark fraction among labeled jets is
\begin{equation}
  f_q=\frac{N_q}{N_q+N_g},
  \label{eq:quarkfraction}
\end{equation}
and the fraction of all jets that receive a label is
\begin{equation}
  t=\frac{N_q+N_g}{N_q+N_g+N_U}.
  \label{eq:coverage}
\end{equation}
The fractions of the inclusive sample assigned quark
and gluon labels are therefore $tf_q$ and $t(1-f_q)$,
respectively. The remaining fraction, $1-t$, is retained
as a separate category.

The two labeling rules can give similar values of $f_q$
while identifying different fractions of the inclusive
sample. A change in $f_q$ then affects a different
proportion of the selected jets under each rule. This
distinction is important when estimating the composition
contribution to the inclusive EEC peak shift, as discussed
in Sec.~\ref{sec:exchange}.

Both labeling rules depend on the event history of a
leading-order $2\to2$ hard scattering. At higher
orders, additional partons can participate in the hard
process, and a unique association with an initiating
parton becomes more difficult. In particular, a soft
gluon can split into a quark--antiquark pair whose
members enter different jets. A flavor assignment based
on the net quark content of each jet can then change
even when the additional radiation carries very little
momentum.

The flavor-$k_T$ algorithm of Banfi, Salam, and
Zanderighi addresses this problem by modifying the
clustering distances to obtain an infrared-safe
definition of jet flavor~\cite{flavourkt}. A related
prescription has been applied to the study of jet
angularities in $Z$+jet production~\cite{zangularities}.
Other approaches are discussed in
Refs.~\cite{caletti,czakon,gauld,caola}. The flavor
fractions reported here are conditional on the two
generator labeling rules defined above.

\section{Flavor-resolved peaks and the underlying event}
\label{sec:flavourpeaks}

Figure~\ref{fig:curves} shows the charged-pair EEC separately for
quark and gluon jets before the momentum spectra are matched.
At both energies the gluon distribution reaches its maximum at a
larger value of $x$ than the quark distribution. An increase in the
relative abundance of gluon jets can therefore move the inclusive
peak toward larger $x$. The size of this change depends on the
shapes and relative heights of the two distributions. The curves
in the figure have been scaled to the same height for display.

The underlying event can also move the peak. A charged particle
from the underlying event can form a pair with a jet fragment
or with another background particle.
At small separations, the area available for an uncorrelated
partner grows with the pair angle. The additional pairs can
therefore shift the maximum toward larger angles.

The background is estimated with two cones of radius $R$ at the
same pseudorapidity as the jet and displaced by $\pm\pi/2$ in
azimuth. A related procedure is used in the ALICE proton--lead
analysis~\cite{aliceperp}. The particles in each cone are rotated
onto the jet axis. Let $H_{JJ}$ and $H_{CC}$ denote the weighted
densities of pairs within the jet and within the cone, respectively.
The density $H_{JC}$ includes all pairs with one particle from
the jet and one from the rotated cone. For unordered pairs the
subtracted density is
\begin{equation}
 H_{\rm sub}=H_{JJ}-H_{JC}+H_{CC}.
 \label{eq:subtraction}
\end{equation}
The jet--cone term removes the estimated contribution from pairs
of a jet fragment and a background particle. It also removes
background--background pairs twice on average. Both particles
can be chosen independently in a jet--cone pair, whereas a pair
within the jet is counted only once. The last term restores
one copy.

A cone is excluded if its axis lies within $2R$ of another jet
above $10\gev$. The estimates from the remaining cones are
averaged. At least one cone must be available. The scalar sum of
the charged and neutral transverse momenta in the cone is
subtracted from the full-jet transverse momentum. Only the charged
contribution is subtracted from $\pt^{\rm ch}$, which must remain
above half its original value. The jet selection and the pair
normalization in Eq.~\eqref{eq:eec} are then recalculated.
Subtraction can thus move a jet into or out of the selected
momentum range.

The effect of subtraction is visible in the separation between
the solid and dashed curves in Fig.~\ref{fig:curves}. The
separation is larger at 13~TeV. For example,
the fitted quark peak moves from 1.88 to $1.61\gev$ after
subtraction at the LHC and from 1.57 to $1.54\gev$ at RHIC.
The larger change at the LHC is consistent with the greater
activity accompanying the hard scattering.

The dotted curves are obtained from independent events generated
without MPI. In this case, secondary scatterings are absent
throughout the event. Cone subtraction estimates their contribution
in an existing event and can also remove radiation from the primary
scattering. The two procedures can select different jets even at
the same reconstructed momentum. At RHIC, for example, the
subtracted gluon peak remains above the peak obtained without
MPI despite the smaller change from subtraction. The residual
differences for both flavors are given in
Appendix~\ref{app:herwig}.

\section{Composition contribution to the peak shift}
\label{sec:exchange}

The upper left panel of Fig.~\ref{fig:gap} shows the inclusive
EECs for matched 15--20~GeV jets. The fitted peak moves from
$1.696\gev$ at RHIC to $2.107\gev$ at the LHC. All selected jets
enter both curves. Assigning a different flavor label to a jet
leaves its particles and their pair weights unchanged. The
inclusive shift is therefore the same under both labeling rules.

The spectra are matched because the peak position varies with
jet momentum. Even with the same momentum limits, more jets can
lie near the lower limit at one energy than at the other.
At each energy,
the distribution of corrected full-jet transverse momentum is
normalized to unit area in the selected range. The average of the
two distributions is taken as the common spectrum. The jets are
then reweighted in $1\gev$ intervals to reproduce this spectrum at
both energies. The charged momentum and the angular distribution
within each flavor can still differ.

To determine the effect of changing the quark fraction, the
inclusive EEC is first expressed in terms of the three jet
categories. Let $H_q$, $H_g$, and $H_U$ denote the average
EEC densities at angle $R_L$ for quark, gluon, and unlabeled
jets, respectively. With
$f_q$ and $t$ defined in Eqs.~\eqref{eq:quarkfraction}
and~\eqref{eq:coverage}, the inclusive density is
\begin{equation}
 H_{\rm incl}=t\bigl[f_q H_q+(1-f_q)H_g\bigr]+(1-t)H_U .
 \label{eq:mixture}
\end{equation}
The same weights give the mean charged momentum of the mixture.
The peak angle is found by fitting the combined curve. Since the
three distributions differ in width and height, averaging their
peak positions would generally give a different result.

Consider first replacing only the RHIC quark fraction by its LHC
value. The fraction of labeled jets, their angular distributions,
and the unlabeled contribution retain their RHIC values.
The change in the fitted peak gives the effect of exchanging
$f_q$ for this choice of inputs. If $f_q$ is replaced last,
the same change in quark fraction is applied to the LHC curves
and to the fraction of jets labeled at the LHC.

Three inputs are exchanged in this way. They are $f_q$, the
fraction $t$ of jets that receive a label, and the three angular
distributions together with their mean charged momenta.
The peak is refitted after each step. The change associated with
each input is averaged over the six possible orders of
replacement~\cite{shapley}. The three contributions sum to the
inclusive shift
\begin{equation}
 \Delta=x_{\rm peak}^{\rm LHC}-x_{\rm peak}^{\rm RHIC}.
 \label{eq:shift}
\end{equation}
The composition share is the contribution from exchanging $f_q$
divided by $\Delta$.

Of the $0.411\gev$ shift in Fig.~\ref{fig:gap}, the change in
quark fraction accounts for $0.250\gev$ under ancestry labeling
and $0.189\gev$ under nearest-parton matching. The corresponding
central shares, 60.7\% and 46.0\%, lie on opposite sides of
one half. The two attributions differ by $(14.7\pm2.1)\%$ of
the inclusive peak shift. The paired comparison resolves this
difference. The nearest-parton result alone does not establish
that the contribution is less than half.

The lower panel of Fig.~\ref{fig:gap} shows where the remaining
shift enters. With nearest-parton matching a larger share is
assigned to changes in the category curves and their mean charged
momenta. In the upper right panel the composition share increases
with jet momentum for both rules. The separation between the
two estimates persists across all three momentum ranges.

In the matched 15--20~GeV sample at the LHC, 78\% of the jets
are labeled by ancestry and 43\% by nearest-parton matching.
The quark fractions among these labeled jets are similar
(Table~\ref{tab:matched-checks}). Under ancestry, a change
in $f_q$ therefore affects a larger fraction of the sample.

On the original spectra the rules agree on the flavor of at
least 99.98\% of the jets identified by both. In the 15--20~GeV
range, jets labeled as gluons by ancestry but missed by
nearest-parton matching account for 30.0\% of all jets at the
LHC and 5.1\% at RHIC (Table~\ref{tab:migrate}). Including
these jets changes both the weight and the shape of the gluon
distribution. The origin of jets left unlabeled even by
ancestry is uncertain. Some may arise from secondary scatterings
or initial-state radiation.

The treatment of the unlabeled jets can be tested by dividing
the sample into jets with a quark label and all remaining jets.
The fraction in the first group, $tf_q$, decreases by nearly
the same amount under both rules.
The gluon and unlabeled distributions are combined, and $tf_q$
is exchanged directly. Averaging over the two possible orders
of changing the fraction and the distributions gives a difference
of $(5.3\pm2.9)\%$ of the same inclusive shift. Grouping the jets
in this way changes both the exchanged fraction and the second
distribution. It does not determine the flavor of the unlabeled
jets. Further checks are given in Appendix~\ref{app:labelled}.

To estimate the statistical uncertainties in Fig.~\ref{fig:gap},
events are divided at random into 512 groups at each energy.
In each bootstrap resample, every group is assigned a Poisson
weight with mean one~\cite{poissonboot}. The same weights are used for both
labeling rules. The common momentum spectrum and all peak fits
are recalculated before the two results are subtracted. The
uncertainties on the simulation results are one bootstrap
standard deviation unless otherwise specified.

\begin{figure*}[tp]
\centering
\includegraphics[width=.94\linewidth]{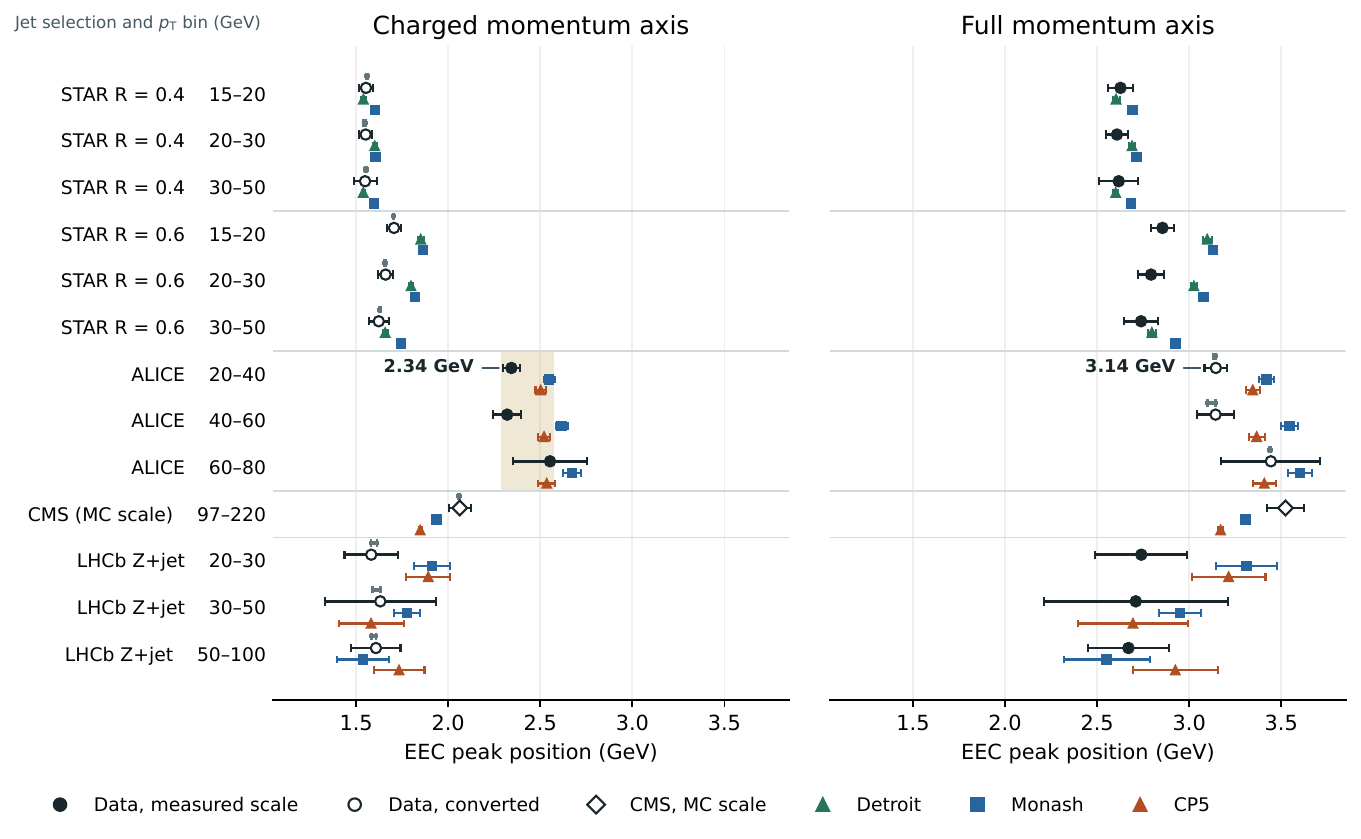}
\caption{Inclusive peak positions for the experimental selections in
Table~\ref{tab:weights}. The same angular peak is shown on the charged
(left) and full-jet (right) momentum scales. Filled circles use the
reported momentum scale. Open circles use the conversion from the
nominal tune. Gray segments span the two tune choices. Open diamonds
indicate that both CMS scales require a simulated mean momentum.
Colored symbols show the simulated peaks. STAR and LHCb points use
published fits. The individual ALICE and CMS points are obtained
from fits to the published spectra in this study. The shaded band
shows the combined ALICE result. Data uncertainties are taken from
the published fits or estimated as described in
Appendix~\ref{app:experimental}. Simulation uncertainties are
statistical.}
\label{fig:data}
\end{figure*}

\section{Comparison with measured inclusive peaks}
\label{sec:data}

The measurements span different jet momenta and use different
particle selections~\cite{star,alice,cms,lhcb}. For each comparison
in Fig.~\ref{fig:data}, the jet and pair requirements of the
corresponding experiment are applied to the simulation
(Table~\ref{tab:weights}). The underlying event is retained.
The comparison is made separately for each selection. The
matched RHIC and LHC samples in Fig.~\ref{fig:gap} have no
direct experimental counterpart.

Each row of Fig.~\ref{fig:data} shows the same jets and particle
pairs in both panels. Only the momentum that multiplies
$R_{\rm peak}$ is changed. The conversion is determined for each
selection from the simulated ratio
\begin{equation}
 k=\frac{\langle\pt^{\rm full}\rangle}
         {\langle\pt^{\rm charged}\rangle}.
 \label{eq:scaleconversion}
\end{equation}
Thus $x_{\rm peak}^{\rm full}=k\,x_{\rm peak}^{\rm charged}$
for the same fitted angle. For a full jet the charged momentum
is the magnitude of the vector sum of the charged constituent
transverse momenta. The common simulation reference uses their
scalar sum. For ALICE the ratio is evaluated for charged jets
matched to a full jet within $R/2$.

Only the ALICE jets are selected by charged momentum. At a given full-jet momentum,
a jet with a larger charged fraction is more likely to pass a
lower cut on charged momentum. This favors smaller values of
$k$ than in a sample selected by full-jet momentum
(Fig.~\ref{fig:selections}). For the 20--40~GeV ALICE selection,
the fitted angle gives $2.34\gev$ on the charged scale and
$3.14\gev$ on the full-jet scale obtained with Monash. The
entire difference comes from the conversion. When the pair
threshold is lowered from 1 to $0.15\gev$ in the ALICE spectra,
the refitted peak on the charged scale moves by only
$0.09\gev$~\cite{alice}.

The STAR comparison illustrates how the choice of fit can
affect the result even when the momentum scale is fixed.
For 15--20~GeV jets with $R=0.4$, the difference between the
Detroit peak and the published STAR peak, defined as simulation
minus data, is $-0.024\pm0.069\gev$.
Near the broad maximum, the two neighboring measured densities
differ by less than 1\%. Small changes in the way these points
enter the fit can move the fitted maximum.

When the common fit of Sec.~\ref{sec:peaks} is applied to both
spectra, the peaks are $2.457\gev$ for STAR and $2.624\gev$
for Detroit. The difference becomes $+0.167\gev$. The sign of
the comparison therefore depends on how the peak is extracted.
With this common fit the Detroit peaks lie above the STAR peaks
for both jet radii and all three momentum ranges. The offsets
range from 0.17 to $0.28\gev$, comparable to the composition
contributions in Fig.~\ref{fig:gap}. Varying the assumed
correlations between the data points tests the sensitivity of
the fit uncertainty. The full covariance is unavailable, so
no significance is assigned to the offsets.

For CMS, the peak angle is obtained from the measured spectrum,
but even the full-jet scale requires a simulated mean momentum.
For LHCb, the forward jet recoils against a $Z$ boson. The
quark fraction is expected to increase with jet momentum in
this selection~\cite{forwardtheory}. The inclusive peak then
becomes less sensitive to the smaller gluon component.

With the peak estimates shown in Fig.~\ref{fig:data}, the nominal
simulations lie within 13\% of the data except for 20--30~GeV
LHCb jets, where Monash minus data is $+0.57\pm0.30\gev$.
A comparison of inclusive peaks alone cannot separate a change
in the flavor mixture from a change in the distribution for
each flavor. Appendix~\ref{app:experimental} gives the selection
and fit checks, including a separate variation of the quark
fraction in the STAR selection.

\section{Generator and subtraction dependence}
\label{sec:model}

In Fig.~\ref{fig:gap} both the collision energy and the tune
change between RHIC and the LHC. Matching the jet momentum
spectra alone cannot separate these two effects. To compare
the two energies with a common tune, the Detroit events at
RHIC are replaced by an independent Monash sample. The LHC events and the target momentum spectrum are
kept fixed. The matched 15--20~GeV shift becomes
$0.379\pm0.016\gev$. Both composition shares are smaller, but
their difference remains $(14.2\pm1.8)\%$ of this shift
(Table~\ref{tab:matched-checks}). The dependence on the labeling
rule therefore persists when the same tune is used at both
energies.

\begin{table}[!htbp]\centering\small
\caption{Inclusive peak shift and composition shares for 15--20~GeV
jets after cone subtraction, before spectrum matching. In the first
four rows the initial event weights and a common leading-jet cut
are used. The arrow joins the RHIC and LHC tunes. CR1 and CR2
vary color reconnection in Monash at both energies. The last two
rows use the selections for the hardest scattering described in
Appendices~\ref{app:slices} and~\ref{app:herwig}. Errors are statistical.}
\label{tab:all-models}
\setlength{\tabcolsep}{1.5pt}
\begin{tabular}{@{}lrrr@{}}\toprule
Model & Shift (GeV) & Nearest (\%) & Ancestry (\%)\\\midrule
Detroit $\to$ Monash & $0.445\pm0.026$ & $42.7\pm3.2$ & $53.9\pm4.2$\\
Monash $\to$ Monash & $0.414\pm0.021$ & $36.8\pm3.4$ & $47.3\pm4.9$\\
CR1 & $0.357\pm0.021$ & $34.4\pm3.0$ & $44.6\pm3.8$\\
CR2 & $0.389\pm0.022$ & $35.5\pm2.9$ & $47.0\pm4.2$\\
\midrule
Pythia (nominal) & $0.420\pm0.014$ & $45.0\pm1.9$ & $59.5\pm2.3$\\
Herwig & $0.286\pm0.037$ & $33.7\pm3.7$ & $68.3\pm9.0$\\\bottomrule
\end{tabular}
\end{table}

For the comparisons in Table~\ref{tab:all-models}, the original
jet momentum spectra are retained at both energies. The first
four rows use the same procedure to select and weight events. With the LHC tune
fixed, replacing Detroit by Monash at RHIC changes the central
ancestry share from 54\% to 47\%. The next two variations
change how color connections are arranged before hadronization.

The first and fifth rows illustrate the effect of event selection.
The tunes are unchanged, but the weights and the leading-jet
requirement differ. The change in the central ancestry share is
comparable to the change from replacing the RHIC tune. In \textsc{Herwig}, a secondary
scattering can be harder than the primary one~\cite{bahr}.
Such events are excluded from the last row
(Appendix~\ref{app:herwig}). The spread across the table
includes changes in event selection as well as in the shower,
hadronization, and underlying-event models. It cannot be used
as an uncertainty on the matched result in Fig.~\ref{fig:gap}.

\begin{table}[!htbp]\centering\small
\caption{Inclusive peak shift and composition shares for
15--20~GeV jets in Detroit at RHIC and Monash at the LHC.
Each sample is matched to the spectrum in Fig.~\ref{fig:gap}.
The jet momentum is corrected for the cone contribution only
in the second row. Errors are statistical.}
\label{tab:ue-match}
\setlength{\tabcolsep}{1.7pt}
\begin{tabular}{@{}lrrr@{}}\toprule
Treatment & $\Delta$ (GeV) & Nearest (\%) & Ancestry (\%)\\\midrule
As generated & $0.583\pm0.016$ & $26.9\pm1.6$ & $37.0\pm1.9$\\
Cone subtraction & $0.411\pm0.019$ & $46.0\pm2.5$ & $60.7\pm3.1$\\
MPI off & $0.355\pm0.024$ & $50.7\pm3.3$ & $73.7\pm5.2$\\
\bottomrule\end{tabular}
\end{table}

To examine the effect of the underlying event, the three
samples in Table~\ref{tab:ue-match} are matched to the same
full-jet momentum spectrum. The largest inclusive
shift is obtained with the underlying event retained and
the smallest with MPI disabled.

A larger share need not imply a larger contribution in GeV.
With nearest-parton matching, the central contribution is
slightly smaller with MPI off than after cone subtraction
($0.180\gev$ compared with $0.189\gev$). Its share rises from
46.0\% to 50.7\% because the total shift is smaller. For
ancestry labeling the contribution ranges from 0.215 to
$0.262\gev$ across the three samples. Most of the variation
in the total shift comes from the other two terms.

Even at fixed full-jet momentum, the selected jets can differ
between samples, as can the fraction assigned a label. The inclusive shifts in Table~\ref{tab:ue-match} thus
need not follow the differences for a single flavor before
matching in Table~\ref{tab:cone-residuals}. The quoted errors
are statistical. The model, selection, and fit variations are
reported separately. The shower, renormalization, and
factorization scales and the parton distributions were held
fixed within each model.

\fig{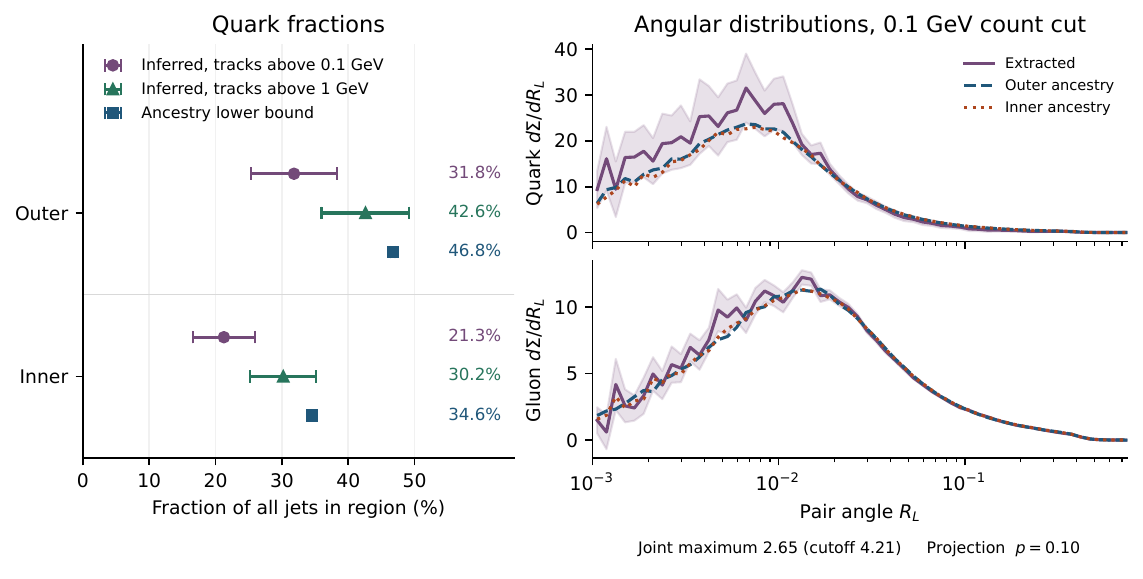}{Quark fractions and angular distributions
in simulated Monash dijets at 13~TeV with $330<\pt<468\gev$.
Left, the fractions inferred by counting charged particles above
$0.1\gev$ (circles) and $1\gev$ (triangles) are compared with the
lower bounds under the ancestry convention (squares). Right,
the quark and gluon EECs extracted with the lower counting threshold
(solid) are compared with the outer (dashed) and inner (dotted)
ancestry distributions. Here $\Sigma$ is the cumulative pair
weight per jet. Bars and shading give one bootstrap standard
deviation at each point. The angular points are correlated.
The maximum and projection tests use both regions, both flavors,
and both labeling rules (Appendix~\ref{app:multiplicity}).}{fig:demix}

\section{Quark fractions from charged multiplicity}
\label{sec:demix}

The exchange in Sec.~\ref{sec:exchange} requires quark fractions
that cannot be read directly from data. The jet topics method uses
two samples with different flavor mixtures to estimate their
quark fractions from the distributions of charged-particle
multiplicity, $N_{\rm ch}$~\cite{topics,operational}. The
simulation allows two separate checks. The inferred fractions
can be compared with the generator labels, and the angular
distributions extracted with these fractions can be compared
with the corresponding quark and gluon EECs.

In Fig.~\ref{fig:demix}, the two samples are drawn from
simulated dijets with CMS-like cuts at 13~TeV. Jets with transverse momenta
of 330--468~GeV are divided into an inner region,
$|\eta_{\rm jet}|<0.65$, and an outer region,
$0.65\leq|\eta_{\rm jet}|<2.1$. This range was selected after
an initial comparison of several samples in CP5. The same
selection is examined in Monash. This exploratory test probes
higher jet momenta than the exchange in Fig.~\ref{fig:gap}.

At low multiplicity the sample is assumed to consist almost
entirely of quark jets. At high multiplicity it is assumed to
consist almost entirely of gluon jets. For a given flavor,
the multiplicity distributions must also be similar in the
two regions~\cite{atlasmult,brewer,cmsopen,atlasfrag}.
Under these conditions the relative abundance of jets at
each end of the two distributions determines the quark
fractions. A change in the probability for a quark jet to
enter the low-multiplicity tail can otherwise be interpreted
as a change in the number of quark jets.

The inferred fractions are compared with the ancestry labels
in the left panel of Fig.~\ref{fig:demix}. The squares give
the fraction of \emph{all} jets assigned a quark label by
ancestry, $tf_q$. Even if every unlabeled jet were a gluon,
these quark jets would remain. This gives a lower bound under
the ancestry convention. The bound depends on the generator
assignment and has no independent experimental status.

When charged particles above $0.1\gev$ are counted, including
those from the underlying event, the Monash estimate in the
outer region is 31.8\%, below the bound of 46.8\%. In the
inner region the estimate is 21.3\%, compared with 34.6\%.
Both deficits exceed the common threshold of the joint test,
although the outer result is marginal
(Appendix~\ref{app:multiplicity}). For CP5, both differences
are consistent with zero.

The extraction is repeated with only charged particles above
$1\gev$ included in the count. The jets are unchanged. In both cases the EEC includes
charged and neutral particles above $1\gev$ with the CMS
pair weights of Table~\ref{tab:weights}. The Monash estimates rise to 42.6\% and
30.2\% in the outer and inner regions, respectively. Neither
deficit is then resolved. The change comes entirely from the
particles included in the multiplicity count.

The generator labels help explain the effect at the lower
threshold. Quark jets in the two regions enter the low-count
tail at different rates. The gluon tail probabilities also
differ. In Monash the two effects lower the inferred fractions
in both regions. In CP5 they largely cancel
(Table~\ref{tab:region}).

The same inferred fractions are then used to extract the
quark and gluon EECs. In each region the inclusive EEC is
expressed as a mixture of the two distributions. If each
flavor has the same distribution in both regions, the two
equations can be solved at each angle. Recombining the
extracted curves with the inferred fractions always recovers
the two input EECs. A separate check is obtained
by comparing the extracted curves with the generator references.

In the right panel of Fig.~\ref{fig:demix}, the extracted
Monash quark density lies above both ancestry curves at
small angles. A common underestimate of the two quark
fractions would produce a shift in this direction. One test
examines the largest difference in units of its uncertainty
over all angles and references. A second test looks for the
angular pattern expected from a common bias in the fractions.
Differences between the regional curves partly offset that
pattern in Monash.

Neither angular test rejected the extracted curves for either
tune at the lower threshold. The same holds for Monash at
$1\gev$. In particular, the Monash curves at the lower threshold
were not rejected even though both inferred fractions fell
below the ancestry bounds.

A separate test examines the precision of the peak positions.
Each extracted peak is compared with the generator peaks for
two regions and two labeling rules. With two flavors this gives
eight comparisons. Neither tune established agreement within
10\% for any of the eight comparisons at either threshold.

\section{Conclusions}
\label{sec:conclusions}

In matched 15--20~GeV jets, the inclusive EEC peak shifts by
$0.411\gev$ between the RHIC and LHC simulations. Changing
the flavor assignment leaves this shift unchanged. The
contribution attributed to the quark fraction depends on
which jets receive a label. Ancestry and nearest-parton
matching assign 61\% and 46\% of the shift to this change,
respectively. The two rules agree on nearly every jet that both
label. Much of the difference arises from jets assigned a
gluon label by ancestry that have no nearby outgoing hard
parton.

The difference persists with a common tune at both energies
and becomes smaller when unlabeled jets are grouped with
gluons. The composition share also depends on the size of
the inclusive shift, which changes with the treatment of
the underlying event. Both the contribution in GeV and its
share of the shift are needed to interpret the comparison.

A comparison across experiments requires common particle cuts,
momentum scales, and peak fits. The measured spectra constrain
the inclusive peak for each experimental selection. They cannot
determine the composition contribution to the matched shift.

In the simulated dijets, the inferred quark fractions depend
on the minimum momentum of the tracks counted. The angular
tests did not reject the Monash curves even when the fractions
fell below the ancestry bounds. An interpretation of a
heavy-ion peak shift therefore requires separate constraints
on the quark and gluon fractions after jet selection and on
how the medium changes the angular distribution within
each flavor.

\begin{acknowledgments}
This work is supported by U.S. Department of Energy Contract No.~DE-FG02-96ER40988.
\end{acknowledgments}

\section*{Data and software availability}
The measured spectra and published peak estimates are available from the
experimental references~\cite{star,alice,cms,lhcb,cmsdata}. The analysis
code and a compact numerical archive are available from the author.

\section*{Use of AI tools}
Claude Opus~5.5 (Anthropic) and GPT-6.2 Astra (OpenAI)
assisted with analysis code, numerical checks, and
manuscript drafting. The author takes responsibility for the code,
analysis, and conclusions.

\appendix
\renewcommand{\thefigure}{\Alph{section}\arabic{figure}}
\renewcommand{\thetable}{\Alph{section}\arabic{table}}
\renewcommand{\theHfigure}{appendix.\Alph{section}.\arabic{figure}}
\renewcommand{\theHtable}{appendix.\Alph{section}.\arabic{table}}
\counterwithin*{figure}{section}
\counterwithin*{table}{section}

\section{Event generation and weighting}
\label{app:slices}

Table~\ref{tab:production} lists the generated samples.
Separate ranges of $\phat$ provide sufficient statistics
where the cross section falls rapidly.

\begin{table*}[tp]
\centering
\small
\caption{Generated events per tune and unweighted jet counts before
spectrum matching. Paired counts follow the order of the settings.
The three groups cover 15--20~GeV jets, experimental selections
before strange-hadron corrections, and multiplicity studies
(15--20~GeV at 7~TeV and 330--468~GeV at 13~TeV). Rows can share
events. The matched RHIC Monash sample uses the leading-jet events
with nominal weights and cuts.}
\label{tab:production}

\begin{tabular*}{.96\textwidth}
{@{\extracolsep{\fill}}lllrr@{}}
\toprule
Selection & $\sqrt{s}$ (TeV) & Tune or model
& Events ($10^6$) & Selected jets\\
\midrule
Cone subtraction & 0.2 & Detroit
& 10.40 & 1,167,703\\
Before subtraction & 0.2 & Detroit
& 10.40 & 1,201,538\\
MPI off & 0.2 & Detroit
& 16.00 & 1,822,577\\
Cone subtraction & 13 & Monash
& 107.02 & 1,153,286\\
Before subtraction & 13 & Monash
& 107.02 & 1,542,150\\
MPI off & 13 & Monash
& 9.00 & 699,627\\
Weighted hard scattering & 13 & Monash
& 11.02 & 996,553\\
Leading-jet cut & 0.2 & Detroit / Monash
& 10.40 & 1,167,703 / 1,175,504\\
Leading-jet cut & 13 & Monash
& 6.50 & 473,693\\
Color reconnection & 0.2 & CR1 / CR2
& 16.00 & 1,821,587 / 1,819,741\\
Generator comparison & 0.2 & Herwig
& 8.00 & 992,846\\
Color reconnection & 13 & CR1 / CR2
& 6.50 & 479,045 / 477,885\\
Generator comparison & 13 & Herwig
& 6.50 & 487,296\\
Veto off / on & 13 & Herwig
& 1.08 & 88,437 / 86,339\\
\midrule
STAR, $R=0.4$ & 0.2 & Detroit / Monash
& 10.40 & 6,014,092 / 6,085,378\\
STAR, $R=0.6$ & 0.2 & Detroit / Monash
& 10.40 & 4,553,538 / 4,630,822\\
ALICE & 5.02 & Monash / CP5
& 9.00 & 2,043,412 / 2,058,247\\
CMS & 13 & Monash / CP5
& 107.02 & 7,972,653 / 8,145,655\\
LHCb & 13 & Monash / CP5
& 3.70 & 47,914 / 40,423\\
\midrule
Multiplicity study, dijet & 7 & Monash
& 1.92 & 206,393\\
Multiplicity study, $\gamma$+jet & 7 & Monash
& 1.12 & 16,297\\
Multiplicity study, $Z$+jet & 7 & Monash
& 0.96 & 15,001\\
CMS-like dijets & 13 & Monash / CP5
& 7.84 & 219,132 / 223,844\\
\bottomrule
\end{tabular*}
\end{table*}

\paragraph{Generator settings.}
The \textsc{Pythia} dijet samples include all hard QCD processes.
The Detroit and Monash tune indices are 33 and 14,
respectively~\cite{detroit,monash}. For Detroit, the MPI scale
is $1.40\gev$ at $200\gev$ with an energy exponent of 0.135.
The double Gaussian matter profile has core radius 0.56 and
core fraction 0.78. The color reconnection mode is 0 with
range 5.4. For CP5 the two-loop coupling at the $Z$ mass is
$\alpha_s(M_Z)=0.118$ for the hard process, showers, and
MPI~\cite{cp5}.

In CR1, reconnection and beam-remnant modes are both 1,
double junction removal is disabled, and the MPI reference
scale is $2.15\gev$. CR2 uses mode 2 with default parameters.
For \textsc{Herwig}, the QCD $2\to2$ processes are generated
with zero minimum invariant mass and the default angular-ordered
shower, cluster hadronization, and MPI model~\cite{herwig}.

\paragraph{Momentum ranges.}
The lower edges in $\phat$ at 200~GeV are 3, 5, 8, 12, 17,
24, 33, and 45~GeV. At 5.02~TeV they are 5, 10, 15, 25, 40,
60, 90, 140, and 220~GeV. At 7~TeV the list extends to 350,
550, and 850~GeV, with a further edge at 1300~GeV at 13~TeV.
The last range is open unless specified otherwise. At 13~TeV
the leading-jet, MPI-off, and \textsc{Herwig} samples cover
$5<\phat<350\gev$.

For $Z$+jet events, $q\bar q\to Zg$ and $qg\to Zq$ are
generated with $Z\to\mu^+\mu^-$ and dimuon mass 60--120~GeV.
The boundaries are 5, 15, 30, 60, 120, and 250~GeV. Only the
7~TeV sample extends above $250\gev$. The corresponding edges
for prompt photons at 7~TeV are 10, 20, 35, 60, 100, 170,
and 300~GeV.

\paragraph{Weight of the hardest scattering.}
For each energy and tune, the hardest-scattering spectrum
in nondiffractive events is divided by the inclusive
hard-scattering spectrum. The ratio corrects the initial
weight of Sec.~\ref{sec:definitions},
\begin{equation}
 r(\phat)=\frac{d\sigma_{\rm ND}/d\phat}
                   {d\sigma_{\rm hard}/d\phat},
 \qquad w_s=\frac{\sigma_s}{N_s}r(\phat).
 \label{eq:correctedweight}
\end{equation}
Adjacent ranges are combined until
each contains at least 1,000 nondiffractive events. A
nondecreasing fit is interpolated linearly and held constant
below the first point. At 13~TeV the ratio reaches unity
at $33.5\gev$ for Monash and $39.4\gev$ for CP5. The samples
are therefore joined at $40\gev$. Per tune, nondiffractive
events below this scale are selected from 100 million inelastic
events and combined with 7.02 million hard events above it.

Replacing the low-momentum sample by weighted hard events
changes the nearest-parton quark and gluon peak shifts for
15--20~GeV jets by $-0.020\pm0.058\gev$ and
$+0.008\pm0.023\gev$, respectively. No change in the
labeled-jet composition share is resolved for either rule.
This check retains $r(\phat)$ and omits the leading-jet cut
of Appendix~\ref{app:herwig}.

\section{Flavor assignments and peak decomposition}
\label{app:labelled}

Table~\ref{tab:migrate} gives the additional quark and gluon
labels assigned by ancestry before momentum matching.

\begin{table}[tbp]
\centering\small
\caption{Flavor assignments after subtraction and before spectrum
matching. The $U\to q$ and $U\to g$ columns give the percentages
of all jets missed by nearest-parton matching and labeled as quarks
or gluons by ancestry. Agreement is evaluated only among jets
labeled by both rules.}
\label{tab:migrate}
\setlength{\tabcolsep}{3pt}
\begin{tabular}{lrrrr}
\toprule
Energy & $\pt$ (GeV) & $U\to q$ (\%) & $U\to g$ (\%) & Agree (\%)\\
\midrule
200 GeV & 15--20 & 7.1 & 5.1 & 99.98\\
200 GeV & 20--30 & 5.1 & 3.1 & 99.98\\
200 GeV & 30--40 & 2.7 & 1.2 & 99.99\\
13 TeV & 15--20 & 6.9 & 30.0 & 99.98\\
13 TeV & 20--30 & 7.2 & 31.1 & 99.98\\
13 TeV & 30--40 & 6.8 & 30.2 & 99.98\\
\bottomrule
\end{tabular}
\end{table}

\begin{table*}[tp]
\centering\small
\setlength{\tabcolsep}{4pt}
\caption{Inclusive shift $\Delta$ after cone subtraction. The first
two numerical columns give the matched result. For the original
spectra, $t_L$ and $t_H$ denote the fractions labeled at RHIC and
the LHC. The last three columns divide the shift among label
coverage, quark fraction, and the category curves with their
mean charged momenta. Shares are averaged over all six orders.}
\label{tab:inclusive}
\begin{tabular}{@{}lrrrrrrrr@{}}
\toprule
 & \multicolumn{2}{c}{Matched spectra}
 & \multicolumn{6}{c}{Original momentum spectra}\\
\cmidrule(lr){2-3}\cmidrule(l){4-9}
$\pt$ (GeV) & $\Delta$ (GeV) & From $f_q$ (\%)
 & $t_L$ (\%) & $t_H$ (\%) & $\Delta$ (GeV)
 & From $t$ (\%) & From $f_q$ (\%) & Curves (\%)\\
\midrule
\multicolumn{9}{l}{Ancestry}\\
15--20 & 0.411 & 60.7 & 98.2 & 78.1 & 0.420 & 15.1 & 59.5 & 25.4\\
20--30 & 0.594 & 69.0 & 98.4 & 87.0 & 0.610 & 10.1 & 67.1 & 22.8\\
30--40 & 0.783 & 78.0 & 98.8 & 92.2 & 0.792 & 2.8 & 76.9 & 20.3\\
\midrule
\multicolumn{9}{l}{Nearest parton}\\
15--20 & 0.411 & 46.0 & 86.6 & 43.2 & 0.420 & 11.2 & 45.0 & 43.8\\
20--30 & 0.594 & 54.5 & 90.9 & 50.3 & 0.610 & 8.8 & 52.9 & 38.3\\
30--40 & 0.783 & 62.7 & 95.5 & 56.4 & 0.792 & 9.1 & 62.2 & 28.6\\
\bottomrule
\end{tabular}
\end{table*}

The composition share increases with momentum on both
spectra (Table~\ref{tab:inclusive}). Restricting the original
sample to jets labeled by nearest-parton matching gives
73--85\% after subtraction. This restriction also changes
the shift used as the denominator.

\begin{table}[tbp]
\centering\small
\caption{Matched 15--20~GeV jets. The decrease in $tf_q$ is the
RHIC fraction minus the LHC fraction. The lower rows give shares
of the corresponding inclusive shift. $U$ denotes unlabeled
jets. All entries are in \%.}
\label{tab:matched-checks}
\setlength{\tabcolsep}{4pt}
\begin{tabular*}{\columnwidth}{@{\extracolsep{\fill}}lrr@{}}
\toprule
Input & Nearest parton & Ancestry\\
\midrule
$t$ at RHIC & 86.7 & 98.2\\
$t$ at the LHC & 43.0 & 77.8\\
$f_q$ at RHIC & 70.5 & 69.2\\
$f_q$ at the LHC & 25.0 & 22.4\\
Decrease in $tf_q$ & $50.4\pm0.2$ & $50.6\pm0.2$\\
\midrule
\multicolumn{3}{@{}l}{Composition share}\\
\midrule
$f_q$ exchanged first & 59.5 & 63.7\\
$f_q$ exchanged last & 33.7 & 55.8\\
Six-order average & 46.0 & 60.7\\
Within 1~GeV intervals & 46.3 & 60.7\\
STAR fit form & 42.4 & 56.2\\
\midrule
Monash at both energies & $39.9\pm1.9$ & $54.1\pm3.0$\\
$U$ grouped with gluons & $68.6\pm4.5$ & $73.9\pm3.4$\\
$U$ fixed at RHIC values & $58.5\pm3.6$ & $63.0\pm3.0$\\
$U$ fixed at LHC values & $34.7\pm1.7$ & $56.2\pm2.5$\\
Peak angle alone & $49.2\pm2.6$ & $64.9\pm3.2$\\
\bottomrule
\end{tabular*}
\end{table}

\paragraph{Unlabeled jets.}
For nearest-parton matching, the share changes from 59.5\%
when $f_q$ is exchanged first to 33.7\% when it is exchanged
last (Table~\ref{tab:matched-checks}). For ancestry, some
intermediate mixtures apply the curve from the 1.8\% of
unlabeled RHIC jets to the much larger unlabeled LHC fraction.

In the fixed-$U$ checks the unlabeled fraction, curve, and
mean momentum are held at one energy. The effect of changing
$f_q$ is averaged over the two sets of labeled curves and
divided by the original shift. For the grouping check the
gluon and unlabeled sums are combined before normalization.
The difference between the attributions decreases by
$(9.4\pm2.2)\%$ of the inclusive shift.

\paragraph{Other checks.}
Exchanging inputs within each $1\gev$ range preserves the
matched spectrum throughout the exchange. The ordering of
the shares also persists for the peak angle alone. With
Monash at both energies, the paired change in the difference
of the two fractional shares is $-0.004\pm0.024$.

For the STAR form, positive densities at the angular centers
are fitted with equal weights over $1\gev<x<6\gev$. The two
attributions differ by $(13.9\pm1.6)\%$ of the resulting
shift. The local Gaussian fit is unstable for one intermediate
ancestry mixture and is excluded from the uncertainty estimate.

\section{Cone subtraction and generator selections}
\label{app:herwig}

\begin{table*}[tp]\centering\small
\caption{Peak after cone subtraction minus the peak with MPI disabled,
in GeV. Independent samples at each energy are compared before
spectrum matching. Both labeling rules are applied to the same jets
within each sample. Errors are statistical.}
\label{tab:cone-residuals}
\setlength{\tabcolsep}{8pt}
\begin{tabular}{@{}llrrrr@{}}\toprule
 & & \multicolumn{2}{c}{Nearest parton} & \multicolumn{2}{c}{Ancestry}\\
Energy & $\pt$ (GeV) & Quark & Gluon & Quark & Gluon\\\midrule
200 GeV & 15--20 & $+0.032\pm0.015$ & $+0.084\pm0.022$ & $+0.041\pm0.017$ & $+0.055\pm0.027$\\
 & 20--30 & $+0.042\pm0.012$ & $+0.051\pm0.031$ & $+0.039\pm0.013$ & $+0.006\pm0.047$\\
 & 30--40 & $+0.015\pm0.014$ & $+0.050\pm0.062$ & $+0.002\pm0.016$ & $+0.059\pm0.065$\\
13 TeV & 15--20 & $+0.026\pm0.053$ & $+0.057\pm0.017$ & $+0.028\pm0.034$ & $+0.017\pm0.015$\\
 & 20--30 & $-0.005\pm0.050$ & $+0.003\pm0.020$ & $+0.007\pm0.032$ & $+0.001\pm0.017$\\
 & 30--40 & $-0.078\pm0.076$ & $+0.041\pm0.040$ & $+0.076\pm0.070$ & $+0.036\pm0.035$\\
\bottomrule\end{tabular}\end{table*}

At RHIC all central differences in Table~\ref{tab:cone-residuals}
are positive. The cones can miss background correlated with
the jet or remove radiation from the primary scattering.
The sign alone cannot distinguish these effects.
For 30--40~GeV Monash jets with
$40<\phat<60\gev$ at 13~TeV, moving the cones from
$\pm90^\circ$ to $\pm60^\circ$ changes the inclusive peak
by $+0.045\pm0.040\gev$.

\paragraph{Event selection.}
In the first four rows of Table~\ref{tab:all-models},
the initial weights $\sigma_s/N_s$ are used. The leading
full jet must satisfy $\pt^{\rm lead}\leq3\phat$ to limit
the influence of rare events with large weights.
Let $s_q$ be the composition share expressed as a fraction
of the shift. Relative to the first row, the paired change
in $s_q$ under ancestry is $-0.066\pm0.038$ for the RHIC
tune change and $+0.055\pm0.043$ for the nominal weights
and selection. Shared events receive identical bootstrap weights.

In the 13~TeV \textsc{Herwig} check, excluding events with a
harder secondary scattering removes 2.4\% of 15--20~GeV jets
but 42.9\% of their weighted yield. The inclusive peak changes
by $+0.057\pm0.079\gev$. The effect on the composition share
is unresolved. In this sample 37.0\% of all selected jets
are missed by nearest-parton matching and labeled as gluons
by ancestry.

\section{Experimental selections and peak uncertainties}
\label{app:experimental}

Both $k$ and $f_q$ are smaller for ALICE than for STAR
(Fig.~\ref{fig:selections}). Transverse activity is highest
for CMS, where hard radiation can also enter the cones.

Each choice of cuts, radius, and momentum range defines
one selection. Two tunes are used for each of 20 selections.
Seven CMS spectra lack a peak fit. For central jets, paired
simulations correct for the decays of long-lived strange hadrons. These
hadrons are stable in the forward sample. The
uncertainty in $k$ enters each converted difference once.

\paragraph{STAR.}
The common fit uses inverse-variance weights from the published
data errors and the mean jet momentum from the tuned
\textsc{Pythia}~6 sample used by STAR~\cite{star}.
For $R=0.4$ and 15--20~GeV jets, the combined uncertainty
is $0.031\gev$ if systematic shifts are coherent across angle
and $0.049\gev$ if they are independent. These choices test
the sensitivity to unknown correlations.

A separate Detroit calculation retains only labeled jets
and allows long-lived strange hadrons to decay. Both rules use the full-jet spectrum and mean momentum of the nearest-parton
sample. Between
$f_q=0.50$ and 0.75 the peak decreases by about $0.09\gev$
per increase of 0.10 in $f_q$ under either rule. This is a
vacuum benchmark for this selection.

\fig{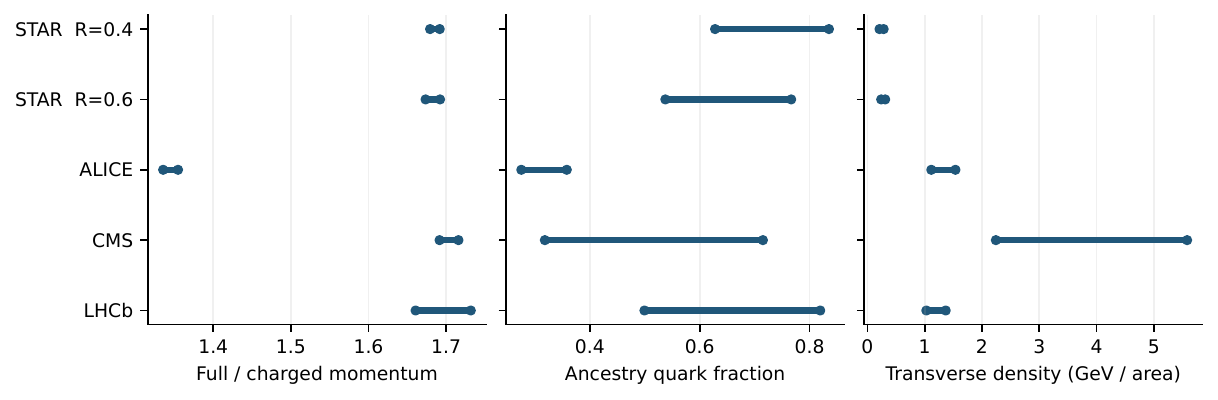}{Simulated properties of the experimental
selections. Each segment spans the momentum ranges and two tunes
for one selection. From left to right the panels show the ratio $k$
in Eq.~\eqref{eq:scaleconversion}, the quark fraction among
ancestry-labeled jets, and the mean charged transverse momentum
per unit area in the two perpendicular cones for particles with
$\pt>0.5\gev$.}
{fig:selections}

\paragraph{ALICE.}
Charged jets at 5.02~TeV satisfy $|\eta_{\rm jet}|<0.5$.
Tracks above $0.15\gev$ enter the jet and those above
$1\gev$ enter the nominal pairs~\cite{alice}. The larger
fit error from independent and coherent systematic shifts
is retained. At 60--80~GeV the uncertainty is conditional
on a successful fit. At 40--60~GeV Monash exceeds the data
refit by $0.296\pm0.081\gev$ on the charged scale.

\paragraph{CMS.}
The two leading jets must each satisfy $\pt>97\gev$ and
$|\eta|<2.1$. Their azimuthal separation must exceed 2 radians~\cite{cms}.
For 97--220~GeV jets the published spectrum has 19 angular
intervals and the correlation block has 22~\cite{cmsdata}.
The largest statistical error from the four possible
consecutive placements is retained. Each systematic source
is varied coherently across angle, with one envelope for
unfolding alternatives. Monash lies $0.217\pm0.102\gev$
below the data refit.

\paragraph{LHCb.}
The forward jets satisfy $2.5<y_{\rm jet}<4$. Charged
hadrons must have $2<y<4.5$ and momentum magnitude
$4<p<1000\gev$~\cite{lhcb}. For 50--100~GeV jets,
Monash minus data is $-0.118\pm0.321\gev$ with the local
Gaussian. The STAR form raises the simulated peak by
$0.373\pm0.224\gev$. This change of function probes a
different effect from varying the experimental fit range.

\section{Multiplicity extraction and statistical tests}
\label{app:multiplicity}

\paragraph{Quark fractions.}
Let $A$ be the sample with lower mean charged multiplicity
and $B$ the other sample. The two normalized distributions
are averaged with equal weights. Starting at either end, each
tail is extended inward until it contains at least 5\% of the
average distribution and 25 effective jets from each sample.
The effective count is $(\sum_J w_J)^2/\sum_J w_J^2$ within
the tail. Counts of 64 or more are grouped. The boundaries
are determined again in each resample.

Let $P_i$ be the probability for a jet in sample $i$ to enter
the indicated tail. If the high tail is purely gluonic and
the low tail purely quark, common multiplicity distributions
for each flavor imply
\begin{align}
 \kappa_{AB}&=\frac{P_A({\rm high})}{P_B({\rm high})}
              =\frac{1-f_A}{1-f_B},\\
 \kappa_{BA}&=\frac{P_B({\rm low})}{P_A({\rm low})}
              =\frac{f_B}{f_A}.
\end{align}
The inferred fractions of quark jets in the two samples are
\begin{equation}
 f_A=\frac{1-\kappa_{AB}}{1-\kappa_{AB}\kappa_{BA}},
 \qquad f_B=\kappa_{BA}f_A .
\end{equation}
For common quark and gluon densities, solving
$H_i=f_iH_q+(1-f_i)H_g$ at each angle gives
\begin{align}
 H_q&=\frac{(1-f_B)H_A-(1-f_A)H_B}{f_A-f_B},\\
 H_g&=\frac{f_AH_B-f_BH_A}{f_A-f_B}.
\end{align}
The same equations give the mean momenta used for the peaks.
A small separation between $f_A$ and $f_B$ amplifies
fluctuations in both curves.

\paragraph{Initial compatibility screen.}
The fractions must satisfy $0\leq f_B<f_A\leq1$ in the original
samples and at least 90\% of resamples. The 2.5th percentile
of $f_A-f_B$ must be positive. Peak differences must be
consistent with zero at the 5\% level, with finite fits in
at least 90\% of resamples. Both peak errors must be below
half the smallest reference quark--gluon separation.
The Monash quark peak at the lower threshold was fitted in
91\% of resamples. All resamples entered the angular test.

Of 366 sample pairs, 10, 4, and 6 passed the initial peak
and angular tests for all eight references at minimum tail
fractions of 2.5\%, 5\%, and 10\%, respectively. The CP5
selection in Sec.~\ref{sec:demix} passed at all three widths.
The separate test of agreement within 10\% divides each
paired peak difference by its reference peak. Two one-sided
tests at the 2.5\% level must establish that the ratio is
above $-0.10$ and below $+0.10$.

\paragraph{Ancestry bounds.}
The same 64 event groups are used at both thresholds.
For each region the inferred fraction minus its ancestry
bound is divided by its bootstrap error. The larger absolute
value is calibrated with centered resamples. At $0.1\gev$
the Monash deficits are 2.30 and 2.83 standard deviations
in the outer and inner regions, above the joint 5\% cutoff
of 2.09. Raising the threshold to $1\gev$ changes the
fractions by $+0.108\pm0.049$ and $+0.089\pm0.037$.

For the common tails in Table~\ref{tab:region}, each class
distribution is averaged over the regions and mixed in the
known regional proportions. The original distributions are
then restored at fixed fractions and tail cuts. The effects
are averaged over both orders, first for quarks and all other
jets, then for gluons and unlabeled jets with their combined
normalization.

\begin{table}[!t]\centering\small
\caption{Multiplicity tails in 330--468~GeV dijets for tracks above
$0.1\gev$. The upper rows give the inner minus outer tail probability
within each ancestry class. The lower rows separate the inferred
quark fraction minus its ancestry lower bound into contributions.
All entries are in \%. The contributions sum to the observed
bias before rounding.}
\label{tab:region}
\begin{tabular}{lrrrr}\toprule
 & \multicolumn{2}{c}{Monash} & \multicolumn{2}{c}{CP5}\\
Tail change & Low & High & Low & High\\\midrule
Quark & $-1.58$ & $-0.04$ & $-0.88$ & $+0.09$\\
Gluon & $-0.26$ & $-0.26$ & $-0.15$ & $+0.37$\\
Gluon + unlabeled & $-0.32$ & $-0.23$ & $-0.17$ & $+0.46$\\\midrule
Contribution & Outer & Inner & Outer & Inner\\\midrule
Common tails & $-1.2$ & $+0.7$ & $-1.3$ & $+0.7$\\
Regional quarks & $-7.4$ & $-8.5$ & $-2.8$ & $-3.9$\\
Regional gluons & $-5.4$ & $-4.6$ & $+4.7$ & $+3.1$\\
Regional unlabeled & $-0.9$ & $-0.9$ & $+0.8$ & $+0.5$\\
Observed bias & $-14.9$ & $-13.3$ & $+1.4$ & $+0.4$\\\bottomrule
\end{tabular}\end{table}

\paragraph{Angular tests.}
Let $e_{rb}$ be the extracted density minus reference $r$ in
angular interval $b$ and $s_{rb}$ its bootstrap standard
deviation. Only positive reference densities with finite,
nonzero errors are used. At least three intervals and finite
differences in at least 90\% of resamples are required.
For Fig.~\ref{fig:demix}, the maximum of $|e_{rb}|/s_{rb}$
is taken jointly over angles, two flavors, two regions,
and two labeling rules.

For common flavor curves, adding the same offset $\epsilon$
to both quark fractions shifts each extracted curve by
$-\epsilon(H_q-H_g)$. A second test measures the component
of the residuals along this pattern. Let $d_b$ be the
ancestry quark density minus the gluon density averaged
over the regions. The statistic is
\begin{equation}
 S=\sum_r\frac{\sum_b e_{rb}d_b/s_{rb}^2}
                   {\sqrt{\sum_b d_b^2/s_{rb}^2}} .
 \label{eq:projection}
\end{equation}
The maximum and $|S|$ are calibrated at the 5\% level
with centered resamples that preserve correlations across
angles and references. The direction and weights in $S$
are fixed. At the lower track threshold the projection
gives $p=0.10$ for Monash and $p=0.75$ for CP5.

For an equal underestimate of 0.15 in both regions with
common flavor curves, each centered residual is shifted by
$0.15d_b$. The probability of detecting this specific bias
increases from 0.57 to 0.80 in Monash and from 0.52 to 0.95
in CP5 when the projection replaces the maximum. In Monash
the actual inferred fractions with common curves give a
projection of 1.96 standard deviations. Regional differences
and the use of individual references reduce it to 1.35,
below the calibrated cutoff of 1.81.

\bibliography{references}
\end{document}